\documentclass[
aps,prapplied,reprint,
superscriptaddress,
amsmath,amssymb,
showkeys,
nobibnotes,nofootinbib,
floatfix
]{revtex4-2}

\usepackage{graphicx}
\graphicspath{{LPNP_PRApplied/}{./}}
\usepackage{textcomp}
\usepackage{microtype}
\usepackage[hidelinks]{hyperref}
\usepackage{orcidlink}
\hypersetup{
pdftitle={Fiber-Optic Platform for Time-Resolved Neutron Scattering from Laser-Pumped Materials},
pdfauthor={Lazar L. Kish, Andrei T. Savici, Tyler K. White, Vlad N. Sedov, Andrey A. Podlesnyak, Matthias D. Frontzek, Barry L. Winn, Igor A. Zaliznyak}
}

\begin{document}
\raggedbottom




\title{Fiber-Optic Platform for Time-Resolved Neutron Scattering from~Laser-Pumped~Materials}

\author{Lazar L. Kish,\orcidlink{0000-0001-7132-8415}}
\altaffiliation{Now at IBM Research, Yorktown Heights, NY, USA.}
\affiliation{Condensed Matter Physics and Materials Science Division, Brookhaven National Laboratory, Upton, NY, USA}

\author{Andrei T. Savici,\orcidlink{0000-0001-5127-8967}}
\author{Tyler K. White}
\author{Vlad N. Sedov,\orcidlink{0000-0001-8875-1869}}
\author{Andrey~A.~Podlesnyak,\orcidlink{0000-0001-9366-6319}}
\author{Matthias D. Frontzek,\orcidlink{0000-0001-8704-8928}}
\author{Barry L. Winn,\orcidlink{0000-0001-6383-4318}}
\affiliation{Neutron Scattering Division, Oak Ridge National Laboratory, Oak Ridge, TN, USA}

\author{Igor A. Zaliznyak,\orcidlink{0000-0002-8548-7924}}
\email[Corresponding author, ]{zaliznyak@bnl.gov}
\affiliation{Condensed Matter Physics and Materials Science Division, Brookhaven National Laboratory, Upton, NY, USA}

\begin{abstract}
We present a laser-pump neutron-probe experimental platform for time-resolved neutron scattering studies of microscopic structural and magnetic correlations in optically excited materials. The platform combines a cryogenic fiber-optic insert for optical excitation and readout with a pulsed diode-laser system synchronized with event-mode neutron data acquisition. We developed data reduction procedures to follow the evolution of the dynamical structure factor, $S(\mathbf{Q},E;t)$, where $t$ is the time elapsed since laser excitation. The method is applicable to neutron diffraction and spectroscopy at both pulsed and continuous-beam neutron sources equipped with event-mode data acquisition systems. The fiber-optic insert requires no optical windows in the cryostat and maintains optical alignment during sample rotation over angular ranges of up to $160^\circ$. We demonstrate the capabilities of the platform by measuring the time evolution of the two-spinon excitation continuum in the quantum spin-chain compound YbAlO$_3$ following resonant optical excitation of Yb$^{3+}$ ions. These measurements allow us to map the time-dependent excitation spectrum and determine the evolution of the effective spin temperature from the detailed-balance relation.
\end{abstract}


\maketitle
\widowpenalty=10000

\section{Introduction}\label{sec:introduction}

Modern quantum materials research increasingly targets functional states of matter driven away from equilibrium. This is especially important for information technologies, where useful states must be prepared, manipulated, stored, read out, and eventually erased through coupling to external fields. In quantum information science, these operations must be performed with high fidelity while preserving quantum coherence until measurement. The operation of functional materials and devices thus often involves transient, nonergodic, and spatially inhomogeneous states far from equilibrium, beyond the scope of many traditional theoretical and experimental approaches developed for studying linear response near equilibrium. Understanding the microscopic processes governing the formation, evolution, and relaxation of such nonequilibrium states requires \textit{operando} measurements of the structure and dynamics of quantum materials.

Laser pump-probe spectroscopy is a well-established approach to studying the nonequilibrium dynamics following optical excitation. In a conventional pump-probe experiment, a laser pulse drives the sample out of equilibrium, and a weaker probe pulse measures its transient response at a variable time delay $t$ after excitation. Ultrafast optical and terahertz probes enable measurements of electronic, lattice, and magnetic dynamics on femtosecond to picosecond timescales~\cite{giannetti2016}.

However, because the wavelengths of optical and terahertz photons are poorly matched to atomic length scales, the accessible momentum transfers are generally restricted to the vicinity of the Brillouin-zone center, providing only limited access to the dispersion of collective excitations. Time-resolved electron and x-ray scattering overcome this limitation, providing access to the spatial and temporal evolution of microscopic correlations in optically excited materials. Laser-pump electron diffraction has been used to study the suppression and recovery of nematic order in FeSe~\cite{konstantinova2019} and the structural distortions associated with the photoinduced closing of the gap at the Dirac point in ZrTe$_5$~\cite{konstantinova2020}. Laser-pump x-ray scattering has enabled measurements of phonon dispersions through time-dependent phonon-phonon correlations~\cite{trigo2013} and of the energy- and momentum-resolved evolution of magnetic correlations in a photodoped Mott insulator~\cite{dean2016}. Much of this work has focused on ultrafast dynamics on femtosecond to picosecond timescales.

By contrast, microscopic processes relevant to classical and quantum information storage, including spin relaxation, domain-wall motion, defect annealing, and glassy dynamics, can occur on much longer timescales, ranging from microseconds to seconds. Of particular interest for quantum information science are rare-earth Kramers ions such as Yb$^{3+}$, which combine optical addressability with potentially long spin coherence times~\cite{awschalom2018,tiranov2026}. The weakly allowed character of optical transitions within the $4f$ shell of rare-earth ions gives rise to long radiative lifetimes of their optically excited states. For example, the radiative lifetime of the $^{2}F_{5/2}$ excited state of Yb$^{3+}$ in YAlO$_3$ is estimated from room-temperature optical spectra to be approximately 0.6~ms~\cite{boulon2008,koerner2020}. Spin coherence times ranging from milliseconds to seconds are sought in quantum information applications, particularly for quantum memories and long-distance quantum communication~\cite{tiranov2026,kindem2020,rancic2018}.

For Yb isotopes with zero nuclear spin ($I=0$), the crystal-field ground-state doublet of Yb$^{3+}$ realizes a purely electronic effective spin-$1/2$ qubit, while optical transitions to excited electronic states provide a means of interfacing these qubits with photons~\cite{kindem2018,kindem2019thesis}. Optical initialization and readout, as well as coherent microwave manipulation of the Zeeman-split electronic spin states, have been demonstrated for individual Yb$^{3+}$ ions in YVO$_4$~\cite{kindem2019thesis} and Ce$^{3+}$ ions in Y$_3$Al$_5$O$_{12}$~\cite{siyushev2014}. The measured spin population lifetimes were 9 and 4.5~ms, respectively, while the corresponding spin-echo coherence times were only 84 and 240~ns~\cite{kindem2019thesis,siyushev2014}. For Ce$^{3+}$, the spin coherence time was extended to 2~ms using dynamical decoupling~\cite{siyushev2014}. All-optical preparation of coherent superpositions of electronic spin states has also been demonstrated for single Ce$^{3+}$ ions~\cite{xia2015}, and coherent manipulation of electronic spins in both the ground and optically excited states for ensembles of nuclear-spin-zero Er$^{3+}$ ions in Y$_2$SiO$_5$~\cite{covafarina2021}.

In $^{171}\mathrm{Yb}^{3+}$, hyperfine coupling of the electronic spin to the $I=1/2$ nuclear spin provides an additional opportunity for implementing qubits using entangled electronuclear states. In $^{171}\mathrm{Yb}^{3+}\!:\mathrm{YVO}_4$, the symmetric and antisymmetric superpositions of the two antiparallel electronic and nuclear spin configurations form a qubit whose transition frequency is insensitive to magnetic-field fluctuations to first order at zero applied field~\cite{kindem2020,kindem2018}. For individual $^{171}\mathrm{Yb}^{3+}$ ions, a qubit lifetime of 54~ms and a spin-echo coherence time of 43.5~$\mu\mathrm{s}$ were measured, with the latter extended to 30~ms by dynamical decoupling~\cite{kindem2020}. Recent demonstrations of photon-mediated entanglement between spatially separated $^{171}\mathrm{Yb}^{3+}$ qubits with an entangled-state coherence time of $9.1\pm0.4$~ms under dynamical decoupling~\cite{ruskuc2025} and microwave-to-optical transduction at the single-photon level using ensembles of these ions~\cite{xie2025} highlight their potential for applications in quantum repeaters and transducers.

Interactions between optically active rare-earth ions can give rise to quantum-entangled many-body states and coherent collective excitations, opening further opportunities for optical manipulation of quantum information. Recently, coherent control and entanglement of two individually optically addressed, dipole-coupled Er$^{3+}$ electronic spins were demonstrated in CaWO$_4$~\cite{xu2026}. At 0.5~K, the two electronic spins exhibited spin-echo coherence times of 100 and 120~$\mu\mathrm{s}$, with a spin relaxation time of 2.5~s measured for the latter~\cite{xu2026}. A particularly simple realization of coupled electronic spin qubits is provided by antiferromagnetic Yb$^{3+}$ dimers in Yb-doped YAlO$_3$~\cite{nikitin2020dimers}. Their nearly isotropic interaction is consistent with an orbital-exchange mechanism~\cite{wu2016orbital,kish2025}. For a pair of nuclear-spin-zero ions, the singlet ground state and the $S_{\mathrm{tot}}^z=0$ component of the excited triplet are, respectively, the antisymmetric and symmetric superpositions of the two antiparallel electronic spin configurations, directly analogous to the entangled electronuclear states implementing the $^{171}\mathrm{Yb}^{3+}$ qubit.

In YbAlO$_3$, the Yb$^{3+}$ ions form antiferromagnetic spin-$1/2$ chains~\cite{Wu_2019}, supporting fractionalized spin excitations with remarkably robust quantum coherence~\cite{kish2025}. Collective magnetic excitations in concentrated rare-earth systems are themselves of interest for quantum information applications, such as coherent microwave-to-optical photon conversion via magnon modes in magnetically ordered rare-earth crystals~\cite{everts2019}. An important question is how resonant optical excitation of ions participating in quantum-entangled many-body states affects the spatial and temporal correlations among their spins and how these correlations evolve as the system relaxes toward equilibrium.

In rare-earth systems relevant to quantum information science, the long lifetimes of optically excited states and nonequilibrium spin populations substantially relax the requirements on the temporal resolution of experimental probes, broadening the range of accessible microscopic observables and sample environments. The microsecond to second timescales of interest here are particularly well suited to time-resolved neutron scattering, a bulk-sensitive probe of microscopic two-point correlations in space and time. Coherent nuclear scattering probes atomic structure and dynamics, while magnetic scattering probes correlations between atomic magnetic moments. Measurements of the neutron scattering intensity as a function of momentum transfer $\mathbf{Q}$, energy transfer $E$, and time $t$ elapsed since laser excitation provide access to the time-dependent dynamical structure factor $S(\mathbf{Q},E;t)$. This quantity contains information on the evolution of structural and magnetic order, short-range correlations, and the spectra of lattice and magnetic excitations. Because neutrons interact weakly with matter, they penetrate deeply into the bulk of samples and into common sample environments such as cryostats, magnets, furnaces, and pressure cells. This makes neutrons especially well suited to \textit{operando} measurements under controlled thermodynamic conditions.




Time-resolved \textit{operando} neutron scattering has been developed for measurements under pulsed magnetic fields~\cite{duc2018}, time-dependent electric fields~\cite{baum2014}, pulsed microwave~\cite{reeder2025} and radio-frequency~\cite{hautle2025} excitation, and laser pumping~\cite{hua2024}. At pulsed neutron sources, the neutron pulse width typically sets a minimum time resolution of order 50--100~$\mu\mathrm{s}$~\cite{hua2026}, enabling stroboscopic measurements of responses with characteristic timescales of a fraction of a millisecond or longer. Time-resolved measurements are also possible at continuous reactor sources by recording event-mode detector data and sorting neutron events relative to time-dependent excitation~\cite{reeder2025}. For both pulsed and continuous neutron beams, the finite neutron transit time through the sample contributes to the time resolution~\cite{glinka2020}. For a typical sample thickness of 5~mm, this time ranges from approximately 2--3~$\mu\mathrm{s}$ for thermal neutrons (15--25~meV) to 7~$\mu\mathrm{s}$ for cold neutrons (3~meV). These capabilities open access to driven dynamics that are slow compared to ultrafast timescales but are highly relevant to quantum materials and information science and cannot be measured under steady-state conditions.

Hua \textit{et al.}~\cite{hua2024} demonstrated laser-pump neutron-probe measurements at the Hybrid Spectrometer (HYSPEC) using free-space optics to deliver laser pulses through the windows of a modified optical Orange $^{4}$He cryostat. Using this setup, they observed nonequilibrium magnon populations in Rb$_2$MnF$_4$, evidenced by a violation of detailed balance between magnon creation (Stokes) and annihilation (anti-Stokes) processes~\cite{hua2026}.


Here we report an alternative fiber-based approach for laser-pump neutron-probe measurements at cryogenic temperatures. A preliminary account of this platform and its application to Yb-based quantum magnets was presented in Ref.~\cite{kish2026ipc}. In this platform, a cryogenic fiber-optic insert delivers laser light directly to the sample inside standard neutron-scattering cryostats. This removes the need for optical windows, simplifies laser-sample alignment during sample rotation, and enables optical excitation in sample environments normally inaccessible to free-space beams. Fiber delivery is particularly useful for the large bulk samples, typically millimeters to centimeters in size, used in neutron scattering experiments. The multi-fiber assembly also enables optical measurements (such as Raman scattering and photoluminescence) or photodiode readout in parallel with the neutron experiment. The enclosed fiber path reduces safety concerns associated with high-power laser beams propagating in free space, facilitating deployment at user facilities. The platform is designed for ease of construction, modularity, and compatibility with different neutron scattering instruments.

In this work, we describe the cryogenic fiber-optic measurement platform and its use with high-power near-infrared (NIR) diode lasers. We performed inelastic neutron spectroscopy using HYSPEC at the Spallation Neutron Source (SNS) and neutron diffraction using the Wide-Angle Neutron Diffractometer (WAND$^2$) at the High Flux Isotope Reactor (HFIR). Here we present the results of time-resolved neutron spectroscopy measurements on the rare-earth spin-chain compound YbAlO$_3$~\cite{kish2025,Wu_2019} at HYSPEC.

\section{Experimental platform}\label{sec:platform}
\begin{figure}[tbp]
\centering
\includegraphics[width=\columnwidth]{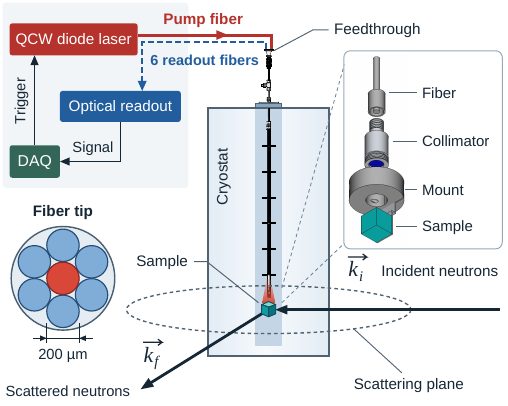}
\caption{Schematic of the fiber-optic platform for laser-pump neutron-probe measurements. The central fiber (red) delivers light from the quasi-continuous-wave (QCW) diode laser to the sample through the fixed-focus collimator. The same collimator couples backscattered light into the six surrounding readout fibers (blue). The data acquisition (DAQ) system records the photodiode signal and provides the laser trigger, which at the SNS is synchronized with the neutron pulses. The insets show the cross section of the fiber bundle at the sample end (left) and an exploded view of the fiber, collimator, sample mount, and sample (right). The incident and scattered neutron wave vectors are denoted by $\mathbf{k}_i$ and $\mathbf{k}_f$, respectively.}
\label{fig:platform}
\end{figure}

\begin{figure*}[tp]
\centering
\includegraphics[width=\textwidth]{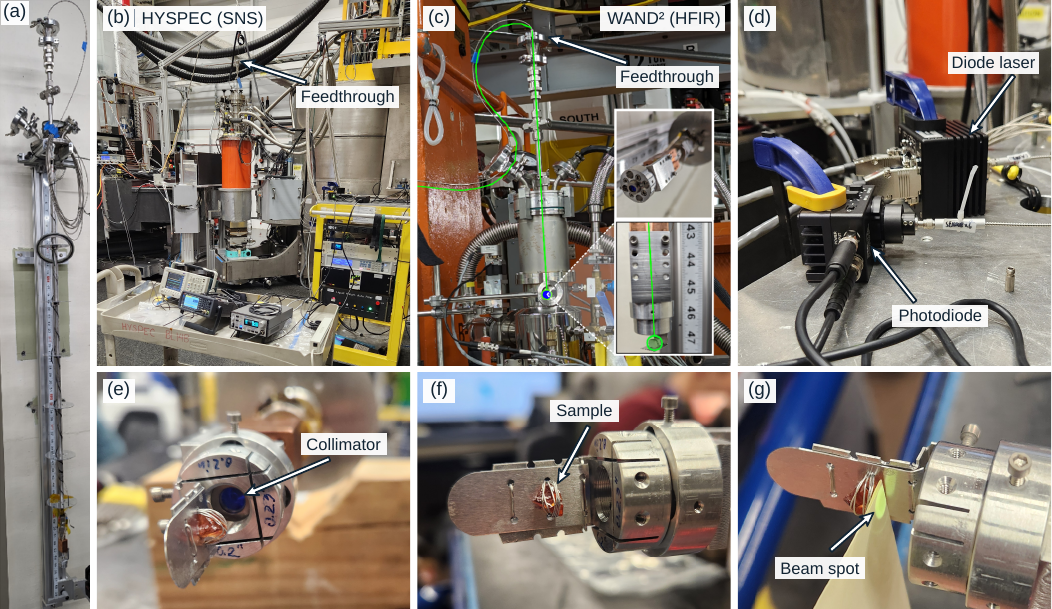}
\caption{Photographs of the laser-pump neutron-probe experimental platform. (a) Fiber-optic insert outside the cryostat. (b),(c) Experimental setups on the HYSPEC spectrometer at the SNS and the WAND$^2$ diffractometer at HFIR, respectively. The green line in (c) indicates the optical path to the sample, with the insets showing two views of the sample mounting assembly. (d) Fiber-coupled diode laser and photodiode used to monitor the backscattered light. (e),(f) End and side views of the fixed-focus collimator and mounted single crystal. (g) Optical beam spot on a viewing card placed between the collimator and the sample.}
\label{fig:setups}
\end{figure*}

Figure~\ref{fig:platform} schematically illustrates the experimental platform, including the peripheral instrumentation and the optical paths for laser delivery and readout through the cryostat insert in a typical neutron scattering geometry. The insets show the arrangement of individual fibers within the bundle and the assembly at the sample end of the insert, including the fixed-focus collimator and sample holder. Figure~\ref{fig:setups} shows photographs of the fiber-optic insert and the experimental platform in use on HYSPEC at the SNS and on WAND$^2$ at HFIR, together with details of the optical instrumentation, sample mounting, and illumination.

In a typical experiment, the sample is mounted on an aluminum holder attached to the lower end of the sample stick [Figs.~\ref{fig:setups}(a), \ref{fig:setups}(e), and \ref{fig:setups}(f)]. The sample stick is then inserted into the variable-temperature sample chamber of an ``Orange'' $^{4}$He flow cryostat [Fig.~\ref{fig:setups}(b)] of the type commonly used at neutron scattering facilities. The sample chamber is usually filled with low-pressure helium exchange gas to provide thermal contact between the sample and the helium-flow-cooled chamber walls. Without laser excitation, the cryostat can reach a base temperature of ${\sim}1.6$~K. Depending on the material, such low temperatures are often necessary to suppress the thermal population of excitations above the energy scale of the quantum dynamics of interest.

The specially designed sample stick [Fig.~\ref{fig:setups}(a)], fabricated at the SNS, carries a custom optical fiber assembly manufactured by XSO Fiber into the cryostat. At the room-temperature end, the seven-fiber cable branches into a single-fiber excitation channel and a six-fiber readout channel. These channels can be coupled to various light sources and optical measurement instruments, respectively, depending on the experimental requirements. At the sample end, the six readout fibers are arranged in a hexagon around the central excitation fiber (left inset of Fig.~\ref{fig:platform}). For safety, the fibers are enclosed in a stainless-steel jacket and integrated into a KF-40 vacuum feedthrough flange at the top of the sample stick [Figs.~\ref{fig:setups}(b) and \ref{fig:setups}(c)], forming a one-piece assembly that prevents light leakage and accidental disconnection. We selected polyimide-coated low-OH silica fibers with a core diameter of 200~$\mu$m for their optimal combination of robustness under thermal cycling and optical transmission over the 400--2400~nm wavelength range.

At the sample end of the insert, laser light exits the central excitation fiber to pass through a custom vacuum-compatible Thorlabs F220SMA fixed-focus collimation package [Fig.~\ref{fig:setups}(e)]. The collimator expands the beam to a diameter of approximately 3~mm at the sample (nominal diameter 2.5~mm) [Fig.~\ref{fig:setups}(g)], commensurate with the dimensions of the relatively large samples typically used for inelastic neutron scattering. The fiber is coupled to the collimator via a standard SMA905 connector, thereby allowing the beam size to be matched to larger or smaller samples by changing the collimator.

We used high-power LDX Optronics laser diodes [Fig.~\ref{fig:setups}(d)] with central wavelengths of 940~nm (3~W, rated operating power 4~W) or 980~nm (1~W, rated operating power 1.25~W). These wavelengths are resonant with the crystal-field-split $^{2}F_{7/2}\rightarrow{}^{2}F_{5/2}$ transitions of Yb$^{3+}$ in our initial target materials, the perovskite and garnet phases of the Yb-Al-O system. The diodes are seated in mounts with built-in thermoelectric cooling (TEC) and driven by an Arroyo 6340 laser current driver. Its nominal modulation bandwidth of 150~kHz is suitable for generating square current pulses of 10~$\mu$s or longer, consistent with the intended time resolution of our measurements.

To operate the laser diodes in quasi-continuous-wave (QCW) mode, we applied a series of square voltage pulses generated by a Keysight 33500B waveform generator to the modulation input of the laser current driver. The waveform generator was triggered by a TTL signal provided by the analog-to-digital readout card (ADC-ROC)~\cite{granroth2018} of the neutron data acquisition system. The trigger was synchronized with neutron data acquisition at both facilities and, at the SNS, also with the neutron pulses.

The fixed-focus collimator also collects light backscattered by the sample and couples it into the six readout fibers, which carry it to measurement equipment outside the cryostat. In most of our initial neutron experiments, the readout fibers were connected to a high-bandwidth photodiode [Fig.~\ref{fig:setups}(d)] that produced an analog voltage signal proportional to the intensity of the backscattered laser light. The ADC-ROC~\cite{granroth2018} digitized and time-stamped this signal, which was logged as metadata in the neutron scattering data files. The recorded signal [Fig.~\ref{fig:timing}(a)] can be used to verify the timing of the laser pulses and diagnose problems with stroboscopic time slicing of the neutron data. In complementary measurements, we also employ an Ocean Insight SR2 NIR spectrometer to measure the photoluminescence spectra induced in the sample by the excitation laser [Fig.~\ref{fig:lpnp-optical}]. We plan to interface the spectrometer with the neutron DAQ system so that time-stamped photoluminescence spectra can be recorded as metadata in the neutron scattering data files.

\section{Time-resolved pump-probe neutron scattering}\label{sec:timing}

\begin{figure}[tbp]
\centering
\includegraphics[width=\columnwidth]{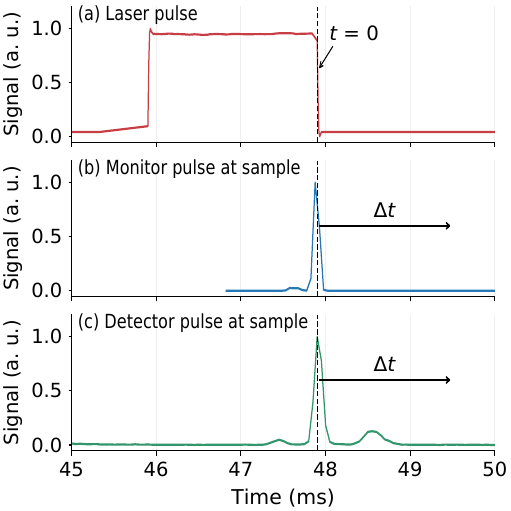}
\caption{Laser and neutron pulse timing at HYSPEC for an incident neutron energy of 3.8~meV. (a) Photodiode signal proportional to the intensity of laser light backscattered by the sample during a representative 2~ms laser pulse. (b),(c) Neutron pulse profiles at the sample reconstructed from the time-of-flight spectra of incident neutrons recorded by the beam monitor and elastically scattered neutrons recorded by the detector array, respectively. The neutron pulse profiles are shown in 50~$\mu$s time intervals. All signals are normalized to their respective maxima. Times on the horizontal axis are measured relative to the SNS source pulse. The vertical dashed line marks the end of the laser pulse, defining $t=0$. The horizontal arrows indicate the direction of increasing pump-probe delay $\Delta t$.}
\label{fig:timing}
\end{figure}

Time-resolved pump-probe methods are relevant for many different types of neutron scattering measurements at both continuous-beam and pulsed neutron sources. In a typical modern neutron diffraction experiment, a collimated beam of neutrons with known incident wave vectors illuminates the sample, and a two-dimensional detector array records the angular distribution of scattered neutrons. Neutron wave-vector magnitudes are selected by Bragg reflection from a monochromator crystal, which acts as a narrow bandpass filter for neutron energies, or determined by measuring the neutron time of flight between two points a known distance apart along the flight path. The resulting diffraction pattern provides information about the chemical structure of the sample through scattering from atomic nuclei and its magnetic structure through scattering from atomic magnetic moments, if present. Inelastic neutron scattering spectrometers such as HYSPEC~\cite{zaliznyak2017} additionally resolve the energy transfer $E$ between the neutron and the sample, yielding spectra that reveal the dispersion of magnetic and vibrational excitations. Time-resolved measurements of these spectra and diffraction patterns allow us to investigate the transient evolution of the system's structure and dynamics following a pump pulse that drives it out of equilibrium.

Our platform for time-resolved pump-probe measurements can be deployed across a wide range of neutron scattering instruments equipped with event-mode data acquisition systems~\cite{granroth2018,peterson2015}. The time stamp recorded for each detected neutron, together with the laser timing and appropriate neutron flight-time corrections, allows determination of the scattering time $t$ at the sample relative to the end of the laser pulse (Fig.~\ref{fig:timing}). Sorting neutron events according to $t$ provides access to the time-dependent dynamical structure factor $S(\mathbf{Q},E;t)$.

At the SNS, neutron pulses arrive at a repetition rate of 60~Hz, corresponding to time intervals of 16.67~ms between successive pulses, each defining a neutron ``frame.'' Time-resolved measurements can be performed stroboscopically by varying the delay between the laser and neutron pulses, with a time resolution of the order of the neutron pulse width at the sample~\cite{hua2024,hua2026}. Additionally, slower dynamics can be followed by pulsing the laser once every several neutron frames and measuring the scattering in successive frames. At HFIR, the sample is continuously illuminated by a high-intensity neutron beam, allowing the time intervals for sorting neutron events relative to laser excitation to be chosen during data analysis. The higher peak intensity typically available at pulsed spallation sources is advantageous for probing short-lived transients following laser excitation. However, for relaxation times long compared to the neutron pulse repetition period, continuous reactor sources can offer the advantage of higher time-averaged neutron intensity.

In a laser-pump neutron-probe experiment, time slicing of neutron scattering data yields inelastic neutron spectra or diffraction patterns at various delays following laser excitation, allowing the time evolution of nuclear or magnetic correlations in the sample to be measured. For both pulsed and continuous neutron beams, the finite neutron transit time through the sample introduces an uncertainty in the scattering time $t$, as neutrons entering the sample simultaneously can scatter at different depths and hence at different times. A cold neutron with an energy of 5~meV travels at a speed of 978~m/s and therefore takes approximately 10~$\mu$s to traverse a sample 1~cm thick along the beam direction. For a typical neutron pulse width of $\sim 50~\mu\mathrm{s}$ at the sample, this contribution is subleading but sets a natural limit on the time resolution achievable by shortening the neutron pulse.

Figure~\ref{fig:timing} illustrates the experimental determination of the neutron pulse arrival time at the sample relative to laser excitation at HYSPEC. The end of the laser pulse, which defines $t=0$, is identified by the falling edge of the photodiode signal proportional to the intensity of the laser light backscattered by the sample [Fig.~\ref{fig:timing}(a)]. The neutron pulse profile at the sample is given, to a good approximation, by the time-of-flight spectrum recorded by incident-beam monitor~2, corrected for the monitor-to-sample flight time [Fig.~\ref{fig:timing}(b)]. The same profile, additionally broadened by the variation in the sample-to-detector flight time over the energy spread of the nominally monochromatic incident beam, is recorded by the detector array for elastically scattered neutrons [Fig.~\ref{fig:timing}(c)].

\begin{table}[!t]
\caption{\label{tab:timing}Neutron pulse timing calibration at HYSPEC for an incident neutron energy of 3.8~meV ($v_n=852.64$~m/s). The sample is located 40.78~m from the source. Distances are given to the nearest centimeter. Flight-time corrections were calculated before rounding. Pulse arrival times were determined from measurements in run~477243. The detector measurements correspond to elastically scattered neutrons.}
\centering
\setlength{\tabcolsep}{1.4pt}
\begin{ruledtabular}
\begin{tabular}{@{}lcc@{}}
Quantity & Monitor 2 & Detector \\
\hline
Distance from source (m) & 37.40 & 45.29 \\
Distance from sample (m) & 3.38 & 4.51 \\
Measured pulse center ($\mu$s) & 43,950 & 53,227 \\
Measured pulse FWHM ($\mu$s)\footnotemark[1] & $\sim 46$ & $\sim 80$ \\
Flight-time correction ($\mu$s) & $+3970$ & $-5293$ \\
Pulse center at sample ($\mu$s) & 47,920 & 47,934 \\
Leading half-maximum at sample ($\mu$s)\footnotemark[2] & 47,895 & 47,909 \\
\end{tabular}
\end{ruledtabular}
\footnotetext[1]{Representative full widths at half-maximum (FWHM) estimated from the neutron time-of-flight spectra measured at the monitor (run~442060) and detector (run~393699) at the same incident neutron energy.}
\footnotetext[2]{Calculated using an incident neutron pulse HWHM of 25~$\mu$s.}
\end{table}

The neutron pulse timing calibration at HYSPEC for an incident neutron energy of 3.8~meV is summarized in Table~\ref{tab:timing}. The arrival time of the neutron pulse center at the sample, $t_n^{\mathrm{sample}}$, was determined independently by adding the monitor-to-sample flight time to the measured arrival time of the pulse center at monitor~2 or by subtracting the sample-to-detector flight time from the measured arrival time of the elastic peak at the detector. The two independent determinations of $t_n^{\mathrm{sample}}$ agree to within 14~$\mu$s, indicating that the contribution of the neutron timing calibration to the systematic error in the pump-probe delay is smaller than the incident neutron pulse half-width at half-maximum (HWHM) of 23--25~$\mu$s. The laser trigger time is given by
\begin{equation}
t_{\mathrm{trig}}=t_n^{\mathrm{sample}}-\delta t_n-\tau_L-\Delta t,
\label{eq:laser-trigger}
\end{equation}
where both $t_{\mathrm{trig}}$ and $t_n^{\mathrm{sample}}$ are measured relative to the SNS source pulse, $\delta t_n$ is the HWHM of the incident neutron pulse, $\tau_L$ is the laser pulse duration, and $\Delta t$ is the pump-probe delay [Fig.~\ref{fig:timing}]. At zero delay, the laser pulse ends at the leading half-maximum of the neutron pulse at the sample. For the monitor-based determination of $t_n^{\mathrm{sample}}=47,920~\mu\mathrm{s}$ and $\delta t_n=25~\mu\mathrm{s}$, this corresponds to $47,895~\mu\mathrm{s}$ after the source pulse. A positive pump-probe delay $\Delta t$ is obtained by advancing the laser pulse by the corresponding time interval.

\begin{table*}[!t]
\caption{Optical excitation regimes investigated in the two laser-pump neutron-probe experiments on YbAlO$_3$ at HYSPEC. Here, $\tau_L$ is the laser pulse duration, $N$ is the number of neutron frames between successive laser pulses, $T_L=NT_{\mathrm{SNS}}$ is the laser repetition period, $D=\tau_L/T_L$ is the duty cycle, and $T_s$ is the temperature recorded by the sample thermometer. At the typical QCW diode current of 1.75~A, the optical output during a pulse was approximately 0.9~W. Assuming 90\% fiber transmission and neglecting collimator losses, the mean incident power at the sample was then $\overline{P}\simeq (0.80~\mathrm{W})D$, with $D$ expressed as a fraction. For measurements at several temperatures, only the lowest temperature attained without additional heating by the sample heater is listed.}
\label{tab:lpnp-regimes}
\centering
\begin{ruledtabular}
\begin{tabular}{ccrrcl}
$\tau_L$ (ms) & $N$ & $T_L$ (ms) & $D$ (\%) & $T_s$ (K) & Measurement protocol \\
\hline
0.1 & 2 & 33.33 & 0.30 & 1.8 & Short-pulse excitation \\
0.2 & 4 & 66.67 & 0.30 & 1.8 & Short-pulse excitation \\
0.8 & 8 & 133.33 & 0.60 & 2.0 & Frame-resolved measurements and delay scans \\
1.0 & 1 & 16.67 & 6.00 & 4.5 & Stroboscopic measurements \\
1.0 & 4 & 66.67 & 1.50 & 2.5 & Reduced repetition rate \\
3.2 & 32 & 533.33 & 0.60 & 1.8 & Frame-resolved measurements and delay scans \\
3.2 & 128 & 2133.33 & 0.15 & 1.6 & Slow relaxation \\
\textbf{3.2} & \textbf{256} & \textbf{4266.67} & \textbf{0.075} & \textbf{1.5} & \textbf{Slow relaxation, Figs.~\ref{fig:spectra2D}--\ref{fig:Fitpars_v_T}} \\
133.2 & 16 & 266.67 & $\approx 50$ & 30.1 & Eight frames on, eight frames off \\
CW & --- & --- & 100 & 33.5 & Steady-state excitation at 0.5~W \\
\end{tabular}
\end{ruledtabular}
\end{table*}

For laser excitation repeated every $N$ neutron frames, the nominal pump-probe delay for the $k$th neutron frame is thus given by
\begin{equation}
\Delta t_k=kT_{\mathrm{SNS}}+\Delta t,\qquad k=0,\ldots,N-1,
\label{eq:lpnp-frame-delay}
\end{equation}
where $T_{\mathrm{SNS}}=16.67$~ms is the neutron pulse repetition period. The frame number within each excitation cycle is recorded as a time-stamped sample log parameter by the DAQ system. Independent control of the laser pulse duration, repetition period, and timing relative to the neutron pulse allows separate adjustment of the excitation energy per pulse, average optical power, and pump-probe delay.

We developed data reduction scripts for HYSPEC using the Mantid framework~\cite{arnold2014}. For event filtering~\cite{peterson2015}, we used the source-to-sample time of flight to determine when each neutron reached the sample relative to the laser pulse. The energy transfer was calculated using the full source-to-detector time of flight. We combined events from equivalent frames of successive excitation cycles and reduced each frame separately using standard workflows~\cite{savici2022}.

\section{Laser-pump neutron-probe spectroscopy of \texorpdfstring{\NoCaseChange{YbAlO$_3$}}{YbAlO₃} at~HYSPEC}\label{sec:hyspec}
To date, our fiber-optic laser-pump neutron-probe setup has been successfully used in experiments on four neutron scattering instruments, namely WAND$^2$ at HFIR and HYSPEC, SEQUOIA, and ARCS at the SNS. Here we demonstrate the capabilities of the platform through time-resolved measurements at HYSPEC of the spinon-continuum excitation spectrum of the quantum spin-chain compound YbAlO$_3$~\cite{kish2025,Wu_2019,Nikitin_NatCom2021} following laser excitation.

The crystal-field ground-state Kramers doublets of Yb$^{3+}$ ions in YbAlO$_3$ can be exactly mapped onto effective quantum spins $S=1/2$ with a large, strongly anisotropic $g$ factor, $g_{zz}=7.6$ and $g_{xx}\simeq g_{yy}=0.46$, corresponding to a saturation magnetic moment of $3.8~\mu_B$ along the local easy axis~\cite{Wu_2019}. Despite the strong anisotropy of the $g$ tensor, the pseudospins in YbAlO$_3$ interact via nearly isotropic antiferromagnetic exchange ($J\simeq 0.21~\mathrm{meV}$) along the crystallographic $c$ axis, forming weakly coupled chains. Above the N\'eel temperature $T_N=0.88~\mathrm{K}$, their zero-field dynamics are well described by the canonical spin-$1/2$ Heisenberg (XXX) chain Hamiltonian, \mbox{$\mathcal{H}=J\sum_i\mathbf{S}_i\cdot\mathbf{S}_{i+1}$}~\cite{kish2025,Wu_2019,Nikitin_NatCom2021}.

In the Bethe ansatz description, the elementary excitations of this Hamiltonian are fractionalized quasiparticles known as spinons, each carrying spin $1/2$~\cite{Zaliznyak_PRL2004}. In the bulk of the chain, local magnetic dipole \mbox{perturbations} can create these topological excitations only in even numbers, predominantly in pairs~\cite{kish2025,Wu_2019,Zaliznyak_PRL2004}. As demonstrated in our earlier work~\cite{kish2025}, spinons in YbAlO$_3$ are remarkably robust against thermal decoherence even at temperatures more than an order of magnitude above $J/k_B$. This behavior is consistent with the integrability of the spin-$1/2$ Heisenberg chain Hamiltonian, which precludes collisional damping of spinons through inelastic scattering. Our objective was to benchmark the setup by measuring any time-dependent changes in the spinon-continuum excitation spectrum after the spin chain was perturbed by a laser pulse resonant with the ${}^{2}F_{7/2}\rightarrow{}^{2}F_{5/2}$ optical transition of~Yb$^{3+}$.

Absorption of a resonant photon by a Yb$^{3+}$ ion promotes it from the ground-state Kramers doublet of the ${}^{2}F_{7/2}$ multiplet to a Kramers doublet of the excited ${}^{2}F_{5/2}$ multiplet. The latter also represents an effective quantum spin $1/2$, whose magnetic moment and interactions with neighboring Yb$^{3+}$ ions are generally different from those of the ground-state doublet. Consequently, an optically excited Yb$^{3+}$ ion can act as a transient magnetic impurity in the spin chain~\cite{nikitin2020dimers,kish2025}. In the sudden approximation, optical excitation of an individual ion thus amounts to a local quantum quench of the spin Hamiltonian. Owing to its spatially localized character, such a perturbation can affect magnetic correlations throughout the Brillouin zone.

The equilibrium magnetic neutron scattering spectra of YbAlO$_3$ above $T_N$ are dominated by the characteristic two-spinon continuum. For the spin-$1/2$ Heisenberg chain at zero temperature, the lower and upper boundaries of this continuum are given by~\cite{kish2025}
\begin{equation}\label{eq:spinon_bounds}
\frac{\pi}{2}J|\sin qd|\leq\epsilon(q)\leq
\pi J\left|\sin\left(\frac{qd}{2}\right)\right|,
\end{equation}
where $q=2\pi L/c$ is the wave vector along the chain and $d=c/2$ is the nearest-neighbor Yb--Yb distance, so that $qd=\pi L$. As discussed in our earlier work~\cite{kish2025}, the lower boundary arises from the existence of a sharp spinon Fermi surface at zero temperature and is progressively smeared out by thermal excitations at $k_BT\gtrsim J$. In contrast, the upper boundary reflects the maximum energy of a spinon pair with a given total wave vector $q$ and remains remarkably well defined at $k_BT\gg J$. In YbAlO$_3$, appreciable additional broadening of the upper boundary occurs only at temperatures above approximately 60~K, consistent with thermal population of excited crystal-field levels~\cite{kish2025}.

In thermal equilibrium, for reciprocal scattering, the dynamical structure factor measured by neutron scattering satisfies the detailed-balance relation \mbox{$S(\mathbf{Q},-E)=e^{-E/k_BT}S(\mathbf{Q},E)$}, where $E=E_i-E_f$ is the energy transferred from the neutron to the sample. Consequently, increasing temperature results in a redistribution of magnetic spectral weight from positive to negative energy transfers, with the spectrum becoming nearly symmetric about $E=0$ for $k_BT\gg |E|$, apart from instrumental resolution effects.

\begin{figure*}[tp]
\centering
\includegraphics[width=0.93\textwidth]{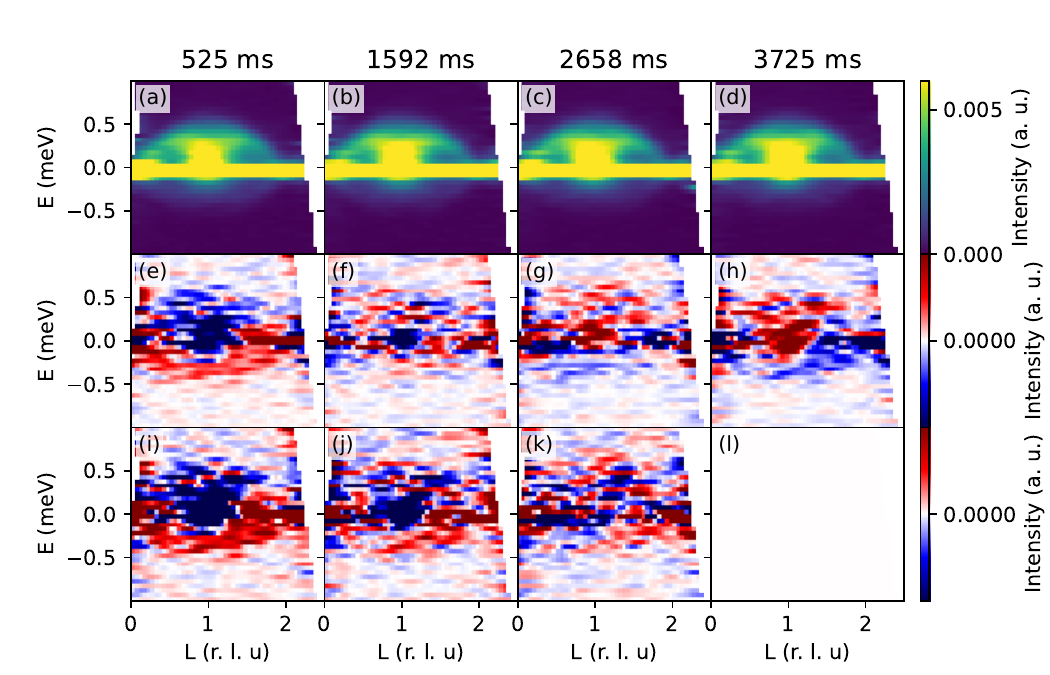}
\caption{Time-resolved neutron scattering spectra $S(L,E;t)$ of YbAlO$_3$ measured at HYSPEC using 3.2-ms laser pulses repeated every 256 neutron frames (4.27~s). The spectra were averaged over successive 64-frame intervals (1.07~s), with the time elapsed since laser excitation indicated above each column at the center of the corresponding interval. (a)--(d) Unsubtracted spectra. (e)--(h) Difference spectra obtained by subtracting the spectrum averaged over all four intervals. (i)--(l) Difference spectra obtained by subtracting the spectrum measured in the last interval. Panel (l) shows zero intensity resulting from subtraction of the last spectrum from itself. Gaussian smoothing with full widths at half maximum of 0.2~\AA$^{-1}$ and 0.05~meV in wave vector and energy, respectively, was applied to facilitate visualization.}
\label{fig:spectra2D}
\end{figure*}

Our measurements were performed on HYSPEC, a direct-geometry time-of-flight neutron spectrometer optimized for inelastic neutron scattering studies of low-energy excitations with both polarized and unpolarized \mbox{neutrons}~\cite{zaliznyak2017}. An incident neutron energy of $E_i=3.8$~meV and a Fermi chopper frequency of 300~Hz were chosen to optimize the neutron flux for time-resolved measurements while providing sufficient energy resolution to characterize the spinon-continuum excitation spectrum of YbAlO$_3$, with a characteristic energy scale of $\sim 0.5$~meV. Neutron scattering data were collected at two detector bank positions, $S2=-36^\circ$ and $-60^\circ$, providing overlapping angular coverage and extending the measurements to larger momentum transfers to cover the entire spinon excitation spectrum (Fig.~\ref{fig:spectra2D}).

We used the same YbAlO$_3$ single crystal ($m\simeq 0.59$~g) studied by Wu \textit{et al.}~\cite{Wu_2019}. The neutron beam illuminated the entire crystal throughout the rotation scans. The sample was mounted on an Al-6061 plate attached to the fiber-optic insert, with the $(00L)$ direction nominally in the horizontal scattering plane. The crystallographic $(00L)$-$(K\,2K\,0)$ plane was inclined by a few degrees to the horizontal plane, allowing normal incidence of the laser beam on a large natural facet of the crystal while retaining access to wave vectors along the spin-chain direction $c^*$. The fiber-optic insert was installed in a 100-mm Orange cryostat. Sample rotation scans covering angular ranges of up to $160^\circ$ were performed while maintaining optical alignment. For the measurements presented below, the sample was rotated at each detector bank position over a range of $100^\circ$, from $-85^\circ$ to $15^\circ$, in $1^\circ$ steps.

In two experiments at HYSPEC, we investigated a broad range of optical excitation regimes, from short laser pulses synchronized with individual neutron pulses to continuous-wave (CW) excitation, as summarized in Table~\ref{tab:lpnp-regimes}. Optical excitation was provided by an LDX-980-PD laser diode with a nominal emission wavelength of 980~nm. For pulsed excitation, the diode was typically operated at a current of 1.75~A, corresponding to an optical output power of approximately 0.9~W. The measured transmission of the fiber-optic cable was approximately 90\%. With a beam diameter of approximately 3~mm at the sample [Fig.~\ref{fig:setups}(g)], the estimated incident power density during the laser pulse was $11~\mathrm{W/cm^2}$, neglecting additional losses in the collimator.

The laser pulse duration and repetition period were varied independently to investigate the effects of the excitation energy per pulse and average optical heating power. For example, increasing the laser pulse duration from 100 to 200~$\mu$s while increasing the repetition period from two to four neutron frames doubled the excitation energy per pulse while maintaining the same average optical power and essentially the same sample temperature (Table~\ref{tab:lpnp-regimes}).

\begin{figure}[!t]
\centering
\includegraphics[width=\columnwidth]{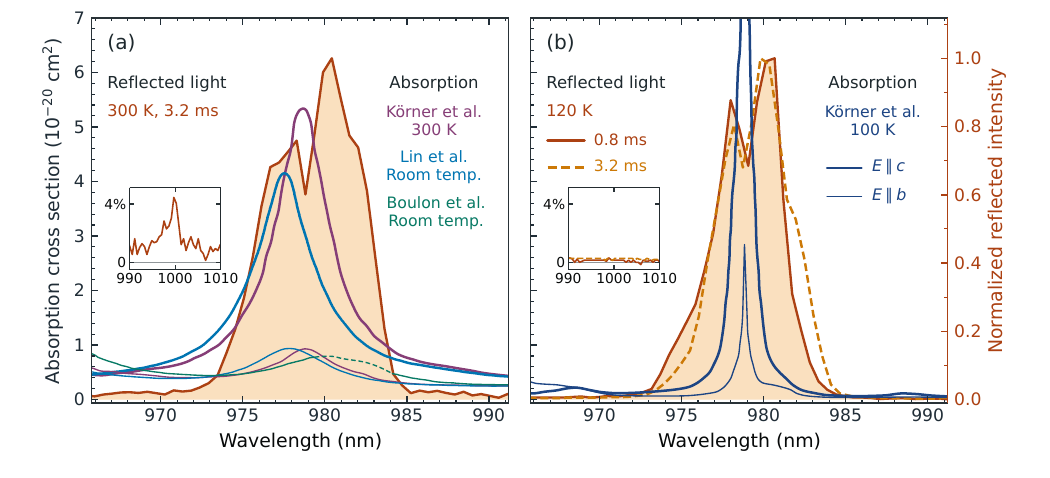}
\caption{Spectra of laser light reflected from the YbAlO$_3$ single crystal (right axis), measured using the Ocean Insight SR2 NIR spectrometer, compared with the polarized absorption cross sections of Yb$^{3+}$ in YAlO$_3$ (left axis) digitized from Refs.~\cite{boulon2008,koerner2020,lin2022}. (a) Reflected-light spectrum measured at 300~K and room-temperature absorption spectra. (b) Two reflected-light spectra measured at 120~K and absorption spectra at 100~K. Thick and thin absorption curves are assigned to $E\parallel c$ and $E\parallel b$, respectively, in the $Pbnm$ setting. The $E\parallel c$ peak at 100~K extends beyond the plotted range. The laser pulses were repeated every 128 neutron frames (2.13~s) in (a) and every eight neutron frames (133~ms) in (b). The reflected-light spectra are normalized to their respective maxima. Insets show the spectral region of Yb$^{3+}$ photoluminescence on an expanded intensity scale. The dashed green segment represents interpolation through a partially obscured portion of the absorption spectrum of Boulon \textit{et al.}~\cite{boulon2008}.}
\label{fig:lpnp-optical}
\end{figure}

Figure~\ref{fig:lpnp-optical} shows the spectra of light reflected from our YbAlO$_3$ sample (right axis) at 300~K (a) and 120~K (b). Superimposed on these spectra are the polarized absorption cross sections of Yb$^{3+}$ in YAlO$_3$ (left axis), digitized from Refs.~\cite{boulon2008,koerner2020,lin2022}. We assigned the polarizations of the absorption curves in Fig.~\ref{fig:lpnp-optical} by comparing the room-temperature spectra over 900--1050~nm. The $b$ and $a$ axes in the $Pnma$ setting of Lin \textit{et al.}~\cite{lin2022} correspond to $c$ and $b$, respectively, in $Pbnm$. Their $b$- and $a$-polarized spectra match those labeled $c$ and $b$, respectively, by K\"orner \textit{et al.}~\cite{koerner2020}. The spectrum labeled $a$ by Boulon \textit{et al.}~\cite{boulon2008} also matches the $E\parallel b$ spectrum in $Pbnm$. The minimum between the two maxima in the reflected-light spectra lies close to the zero-phonon absorption line of Yb$^{3+}$ at 978.5~nm~\cite{koerner2020}, which is considerably stronger for $E\parallel c$ than for $E\parallel b$.

The weak feature near 1000~nm in the reflected light collected at 300~K is consistent with Yb$^{3+}$ fluorescence. In Yb$^{3+}$-doped YAlO$_3$, K\"orner \textit{et al.}~\cite{koerner2020} report an emission peak at 999.2~nm, and Wang and Yin~\cite{wang2026cooling} report a mean fluorescence wavelength of 998.9~nm and an external quantum efficiency of $(98.04\pm0.30)\%$ at 300~K for 2\% Yb$^{3+}$ doping. In our sample, this feature is not visible at 120~K, although the reflected-light spectra alone cannot establish how cooling changes the fluorescence yield or lifetime.

Assuming similar absorption cross sections $\sigma_{\mathrm{abs}}(\lambda)$ in stoichiometric YbAlO$_3$, where the Yb$^{3+}$ number density is $n_{\mathrm{Yb}}\simeq 2.0\times10^{22}~\mathrm{cm^{-3}}$~\cite{Wu_2019}, we estimate the optical penetration depth, $\ell(\lambda)=[n_{\mathrm{Yb}}\sigma_{\mathrm{abs}}(\lambda)]^{-1}$, at 980~nm and room temperature to be approximately \mbox{13--25~$\mu$m} for $E\parallel c$ and \mbox{63--75~$\mu$m} for $E\parallel b$. To account for the finite laser bandwidth, we averaged the transmission factor $\exp[-z/\ell(\lambda)]$ at depth $z$ over the laser spectrum and the two polarizations, assuming equal power in each. We approximated the incident spectra over 970--987~nm by the reflected-light spectra measured at 300 and 120~K and used the absorption cross sections of K\"orner \textit{et al.}~\cite{koerner2020} at 300 and 100~K, respectively. The effective penetration depth, at which the total optical power falls to $1/e$ of its value just inside the crystal, is estimated to be approximately 40~$\mu$m at 300~K and 120~$\mu$m at 100~K. The corresponding 90\% absorption lengths are approximately 0.14 and 0.5~mm, respectively. The strong wavelength dependence of the absorption cross section, particularly at low temperatures, allows substantially deeper penetration of the spectral components away from resonance.

For a circular laser spot of diameter $D\simeq 3$~mm fully contained on the crystal facet, the fraction of the neutron-probed volume $V\simeq 72~\mathrm{mm}^3$ illuminated to a depth $z$ is $f(z)\simeq \pi D^2z/(4V)$. Within one effective penetration depth, this fraction is approximately 0.4\% at 300~K and 1.2\% at 100~K. We estimate that 90\% of the pump energy entering the crystal is absorbed in approximately 1.4\% of the sample volume at 300~K and 4.6--5.0\% at 100~K for the two spectra in Fig.~\ref{fig:lpnp-optical}(b).

Optical excitation reduces the population of Yb$^{3+}$ ions available for resonant absorption, potentially increasing the penetration depth of the laser light. For the sample size and laser intensities used in our experiments, however, the estimated excited-state population is sufficiently small that the effect of bleaching on the penetration depth of the incident laser light can be neglected within the accuracy of the present estimates. Reabsorption of photons emitted in the radiative decay of the ${}^{2}F_{5/2}$ multiplet can transfer optical excitation to other Yb$^{3+}$ ions, including those outside the volume directly illuminated by the laser. Such radiation trapping, observed in Yb$^{3+}$-doped YAlO$_3$~\cite{boulon2008}, can increase both the spatial extent and the effective lifetime of the optical excitation. In stoichiometric YbAlO$_3$, concentration quenching can counteract this increase in lifetime by enhancing nonradiative relaxation.

For the time-resolved neutron scattering measurements presented below, the cryostat was operated at its base temperature, with a sample thermometer reading of approximately 1.5~K. The laser was pulsed for 3.2~ms once every 256 neutron frames (4.27~s), at zero nominal pump-probe delay in the first frame. The estimated incident pulse energy and fluence were 2.6~mJ and $36~\mathrm{mJ/cm^2}$, respectively, corresponding to a time-averaged incident optical power of 0.60~mW. The effective spin temperature of the sample was determined from the measured neutron spectra using the detailed-balance relation, as described below.

At a wavelength of 980~nm, the incident pulse energy of 2.6~mJ corresponds to approximately $1.3\times10^{16}$ photons, compared with $1.4\times10^{21}$ Yb$^{3+}$ ions in the crystal. Even if each incident photon excites one Yb$^{3+}$ ion and no excitations decay during the pulse, the fraction of all Yb$^{3+}$ ions in the excited ${}^{2}F_{5/2}$ multiplet is at most about $10^{-5}$. For a quantitative estimate, we assume complete absorption of a rectangular 3.2~ms pulse and exponential decay with a time constant of 0.6~ms, the radiative lifetime estimated for dilute Yb$^{3+}$ in YAlO$_3$~\cite{boulon2008,koerner2020}. We then obtain an excited-state population of approximately $2.4\times10^{15}$ ions at the end of the pulse, corresponding to a fraction of $1.7\times10^{-6}$ of all Yb$^{3+}$ ions in the sample. Using the absorption lengths estimated above for 3.2~ms pulses and neglecting spatial redistribution of the excitation, we estimate that the excited-state fractions within the volumes absorbing 90\% of the pump energy are approximately $1.1\times10^{-4}$ at 300~K and $3\times10^{-5}$ at 100~K.

\begin{figure*}[tp]
\centering
\includegraphics[width=\textwidth]{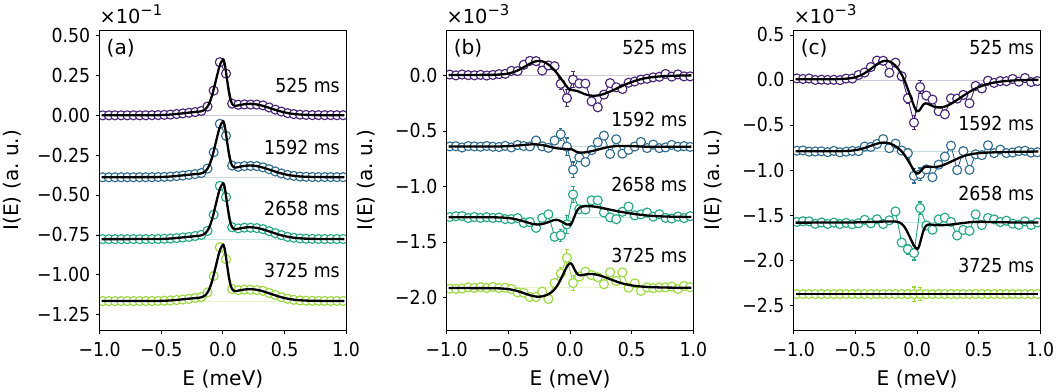}
\caption{Time-resolved wave-vector-integrated neutron scattering spectra $S(E;t)$ of YbAlO$_3$ measured using 3.2-ms laser pulses repeated every 256 neutron frames (4.27~s), corresponding to the measurements shown in Fig.~\ref{fig:spectra2D}. (a) Unsubtracted spectra. (b) Difference spectra obtained by subtracting the spectrum averaged over all four time intervals. (c) Difference spectra obtained by subtracting the spectrum measured in the last interval. Black curves show fits using the damped harmonic oscillator model with an asymmetric Gaussian elastic peak and a constant background in (a) and the corresponding differences between fitted spectra in (b) and (c). Successive spectra are vertically displaced for clarity.}
\label{fig:spectra1D}
\end{figure*}

\begin{figure}[tbp]
\centering
\includegraphics[width=0.95\columnwidth]{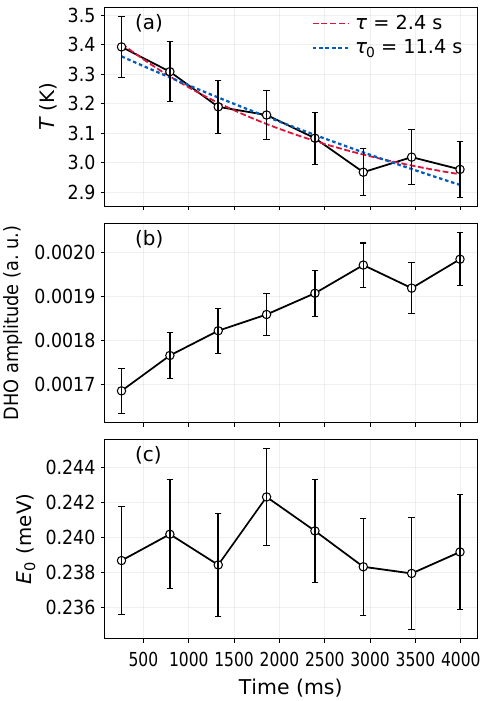}
\caption{Time dependence of the parameters extracted from fits of the wave-vector-integrated neutron scattering spectra of YbAlO$_3$ using the damped harmonic oscillator model. The data shown in Figs.~\ref{fig:spectra2D} and~\ref{fig:spectra1D} were rebinned into 32-frame intervals (0.53~s). (a) Effective spin temperature $T$. The dashed curves represent fits to $T(t)=T_0+\Delta T e^{-t/\tau}$, with $T_0$ treated as a free parameter (red, longer dashes) or fixed at 1.8~K (blue, shorter dashes), yielding characteristic cooling times of $\tau=2.4\pm1.1$~s and $\tau_0=11.4\pm1.4$~s, respectively. (b) Oscillator amplitude $A$. (c) Characteristic oscillator energy $E_0$. Error bars show the uncertainties in the fitted parameters. Solid lines are guides to the eye.}
\label{fig:Fitpars_v_T}
\end{figure}

Figure~\ref{fig:spectra2D} shows the two-dimensional neutron scattering spectra $S(L,E;t)$ integrated over wave vectors transverse to the spin chains. The scattering intensities were averaged within four successive 64-frame intervals (1.07~s each), with the bin center times indicated above the corresponding columns. Gaussian smoothing with full widths at half maximum of 0.2~\AA$^{-1}$ and 0.05~meV in wave vector and energy, respectively, was applied to make subtle time-dependent changes in the spectra more apparent. Panels (a)--(d) show the characteristic two-spinon spectra without background subtraction. Panels (e)--(h) and (i)--(l) show the difference spectra obtained by subtracting from each spectrum the spectrum averaged over all four intervals and that measured in the last 64-frame interval, respectively.

Figure~\ref{fig:spectra1D} shows waterfall plots of the corresponding wave-vector-integrated spectra $S(E;t)$, with panels (a), (b), and (c) corresponding to the top, middle, and bottom rows of Fig.~\ref{fig:spectra2D}, respectively. Both representations reveal a redistribution of magnetic spectral weight from negative to positive energy transfers with increasing time after laser excitation, consistent with cooling of the spin system following laser-induced heating.

Assuming that the spin populations at each time delay can be characterized by a common effective temperature, we determine this temperature from the relative intensities of neutron energy-gain and energy-loss scattering using the detailed-balance relation. For each time interval, the wave-vector-integrated spectrum $S(E;t)$ was fitted using a phenomenological damped harmonic oscillator (DHO) model for the magnetic \mbox{excitations}, numerically convolved with the instrumental energy resolution function $R_0(E)$ evaluated at zero \mbox{energy transfer},
\begin{equation}\label{I_DHO}
\begin{aligned}
I_{\mathrm{DHO}}(E)
&=\int dE'\,R_0(E-E')\frac{A}{1-e^{-E'/k_BT}}\\
&\quad\times\frac{2\Gamma E'}{(E'^2-E_0^2)^2+4\Gamma^2 E'^2},
\end{aligned}
\end{equation}
where $A$, $E_0$, and $\Gamma$ are the oscillator amplitude, characteristic energy, and damping parameter, respectively. These three parameters were fitted to the data together with the effective spin temperature $T$ at each time delay $t$ after the laser pulse. The fitting function also included an asymmetric Gaussian elastic peak and a constant background. Since the energy transfers of interest were small compared to the incident neutron energy of 3.8~meV, the energy dependence of the instrumental resolution was neglected. The resulting fits are shown by the black curves in Fig.~\ref{fig:spectra1D}(a).

To quantify the time dependence of the spectral parameters and the effective spin temperature, the same dataset was rebinned into 32-frame intervals (0.53~s) and the fits were repeated. Figure~\ref{fig:Fitpars_v_T} shows the resulting time dependence of the effective spin temperature $T$ (a), oscillator amplitude $A$ (b), and characteristic energy $E_0$ (c). The fitted damping parameter $\Gamma$ remained approximately constant within experimental uncertainty, with values ranging from 0.063 to 0.076~meV. The spin temperature decreases from $3.39\pm0.10$~K to $2.98\pm0.09$~K over the measured time interval. Fitting the time dependence of the spin temperature to a decaying exponential function, \mbox{$T(t)=T_0+\Delta T e^{-t/\tau}$}, yields $T_0=2.84\pm0.14$~K and a characteristic cooling time of $\tau=2.4\pm1.1$~s. Fixing $T_0=1.8$~K to extrapolate cooling toward a representative base temperature of the cryostat yields a considerably longer characteristic cooling time of $\tau_0=11.4\pm1.4$~s. Both fits describe the measured temperature evolution comparably well, reflecting the strong correlation between the extrapolated asymptotic temperature and the cooling time over the limited time interval between successive laser pulses.

In the periodic steady state, the rise in spin temperature during each laser pulse equals the temperature drop between successive pulses. Extrapolating the fits in Fig.~\ref{fig:Fitpars_v_T}(a) to the beginning and end of the laser repetition period $T_L=4.27$~s, we estimate the spin temperatures immediately before and after each pulse as $T_-\simeq T(T_L)$ and $T_+\simeq T(0)$, respectively. The spin temperature rises from 2.95 to 3.47~K for the fit with $T_0$ free and from 2.90 to 3.40~K for $T_0=1.8$~K. Thus, both fits yield a rise of approximately 0.5~K per pulse despite the difference in cooling times.

To compare the temperature rise inferred from detailed balance with that expected from laser heating, we integrate the zero-field molar heat capacity $C_p(T)$ of YbAlO$_3$ reported by Wu \textit{et al.}~\cite{Wu_2019} in their Supplementary Fig.~S1(a). Assuming uniform heating and spin-lattice equilibrium, the heat input per pulse is $Q=(m/M)\int_{T_-}^{T_+} C_p(T)\,dT$, where $M$ is the molar mass of YbAlO$_3$. Complete thermalization of the incident pulse energy of 2.6~mJ in the 0.59~g crystal would raise its temperature from 1.50 to 1.90~K for an isolated pulse or from 2.95 to 3.94~K for the initial temperature inferred from the fit with $T_0$ free. The two fits give $Q=1.52$ and 1.50~mJ, respectively, or approximately 58\% of the incident pulse energy. Treating the uncertainties in the eight spin temperatures as independent gives an estimated uncertainty of 0.4~mJ in $Q$. Using only the magnetic contribution to the heat capacity, shown in Supplementary Fig.~S1(b) of Ref.~\cite{Wu_2019}, reduces both estimates by about 2\%.

Thus, upon thermal equilibration, the magnetic degrees of freedom account for approximately 98\% of the increase in the internal energy of the crystal. The corresponding increase in magnetic energy of approximately 1.48~mJ per pulse amounts to 6.5~$\mu$eV per Yb$^{3+}$ ion, or about $0.03J$. A local quantum quench can generate nonequilibrium spin excitations on short timescales. An energy transfer of order $J$ per absorbed photon, however, would account for only about 0.4~$\mu$J per pulse even for complete absorption.

The much larger thermal response inferred from detailed balance requires efficient conversion of optical energy into low-energy excitations. For excitation at 980~nm and fluorescence near 1000~nm, the difference between the incident and emitted photon energies is only about 2\% of the incident photon energy. Migration of the optical excitation to impurities or defects followed by nonradiative relaxation~\cite{boulon2008} could contribute to the substantially larger heat deposition inferred here. Reabsorption of fluorescence photons can also increase the probability of such relaxation. Quantifying these contributions requires measurements of the absorbed pump energy and the escaping fluorescence at low temperatures.

In YbAlO$_3$, the strongly anisotropic spatial distribution of the $4f$ electronic wave functions provides a microscopic mechanism for preferential propagation of optical excitations along the spin chains. Owing to the sixfold symmetry of the $L=3$ orbital wave function and its orientation imposed by the crystal field, appreciable overlap of the $4f$ orbitals of neighboring Yb$^{3+}$ ions occurs predominantly along the crystallographic $c$ axis~\cite{wu2016orbital,nikitin2020dimers}. Efficient transfer of optical excitation energy between neighboring Yb$^{3+}$ ions has been reported for Yb$^{3+}$ dimers in Cs$_3$Y$_2$Br$_9$ doped with 10\% Yb$^{3+}$~\cite{hehlen1996}. In YbAlO$_3$, resonant exchange-mediated transfer could allow the optical excitation to propagate by hopping between nearest neighbors along the chains, much like the magnetic excitations. The degree of anisotropy of this hopping also depends on the orbital composition of the optically excited Kramers doublet of the ${}^{2}F_{5/2}$ multiplet. By successively perturbing the local exchange interactions, the propagating optical excitation could itself generate a nonequilibrium distribution of magnetic excitations. A purely elastic hop, however, transfers no net energy to the spin system.

Heat transport transverse to the spin chains in YbAlO$_3$ is expected to be dominated by phonons~\cite{mokhtari2023}. Although phonons account for only a small fraction of the heat capacity at the temperatures of our measurements, they can efficiently redistribute energy between the spin chains. Using the low-temperature thermal conductivity measured along the $b$ axis~\cite{mokhtari2023} (see also Ref.~\cite{mokhtari2025} for measurements above 50~K) as representative of transverse heat transport, $\kappa_\perp\sim 7~\mathrm{W\,m^{-1}\,K^{-1}}$ near 3~K, and the total volumetric heat capacity $C_{\mathrm{vol}}\simeq 4\times10^4~\mathrm{J\,m^{-3}\,K^{-1}}$~\cite{Wu_2019}, we estimate the thermal diffusivity $D_{\mathrm{th}}=\kappa_\perp/C_{\mathrm{vol}}\sim 2\times10^{-4}~\mathrm{m^2/s}$. For a crystal dimension $L\simeq 6$~mm, the characteristic relaxation time of the slowest spatially nonuniform temperature mode is $\tau_{\mathrm{diff}}\simeq L^2/(\pi^2 D_{\mathrm{th}})\sim 20$~ms. Assuming local spin-lattice equilibrium, the temperature should therefore become nearly uniform throughout the crystal within approximately 0.1~s, considerably shorter than the 0.53-s averaging intervals in Fig.~\ref{fig:Fitpars_v_T} and the observed cooling times of several seconds.

The substantial rise in spin temperature after each laser pulse suggests efficient nonradiative transfer of optical excitation energy to the magnetic degrees of freedom. The simplest explanation for the observed slow cooling of the spin system is that it reflects the cooling of the sample following laser heating. The long cooling times, however, raise the possibility that the spin system itself cools more slowly than the lattice, with both spin-lattice relaxation and heat transfer from the sample to its cryogenic environment contributing to the observed time dependence of the spin temperature. Intrinsic spin relaxation on a timescale of seconds would be surprising. Nevertheless, unusually long relaxation times of collective magnetic excitations were recently reported by Hua \textit{et al.}~\cite{hua2026}, who inferred magnon-phonon relaxation times of order hundreds of milliseconds from laser-pump neutron-probe measurements on Rb$_2$MnF$_4$. Simultaneous time-resolved measurements of the spin and lattice temperatures would allow these two contributions to be distinguished.

\section{Summary and Outlook}\label{sec:summary}

We have developed a fiber-optic experimental platform and the associated data acquisition and reduction procedures for time-resolved laser-pump neutron-probe measurements. The use of optical fibers for laser delivery and optical readout enables measurements in standard neutron scattering sample environments without optical windows and preserves the optical alignment during sample rotation. The platform has been successfully deployed on four neutron scattering instruments at the SNS and HFIR. The methodology is applicable to both neutron diffraction and spectroscopy at continuous-beam and pulsed neutron sources equipped with event-mode data acquisition systems.

We demonstrated the capabilities of this platform in time-resolved inelastic neutron scattering measurements of the quantum spin-chain compound YbAlO$_3$ at HYSPEC, performing sample rotation scans over angular ranges of up to $160^\circ$. The measurements presented here allowed us to map the time evolution of the two-spinon excitation continuum following resonant optical excitation of Yb$^{3+}$ ions. The redistribution of magnetic spectral weight between neutron energy-gain and energy-loss processes allowed us to determine the effective spin temperature as a function of time elapsed since laser excitation using the detailed-balance relation. These measurements revealed substantial heating of the spin system, consistent with efficient nonradiative transfer of optical excitation energy to the magnetic degrees of freedom, followed by surprisingly slow cooling on a timescale of seconds.

An important aspect of the methodology developed here is the ability to follow the evolution of microscopic structural and magnetic correlations through measurements of the time-dependent dynamical structure factor $S(\mathbf{Q},E;t)$. At HYSPEC, for an incident neutron energy of 3.8~meV, the two independent determinations of the neutron pulse arrival time at the sample agreed to within $14~\mu\mathrm{s}$, substantially less than the incident neutron pulse width of approximately $50~\mu\mathrm{s}$ (FWHM). Depending on the neutron instrumentation and experimental configuration, relaxation processes with characteristic times ranging from tens of microseconds to seconds and longer can be investigated.

The modular design of the fiber-optic platform allows the wavelength, power, temporal structure, and spatial extent of the optical excitation to be adapted to the material system and scientific problem of interest. Important experimental considerations include the optical penetration depth, the fraction of the sample volume probed by neutrons that is optically excited, and the reproducibility of the excitation-relaxation cycle required for accumulating sufficient neutron counting statistics in stroboscopic measurements.

Of particular interest for quantum information science is the possibility of investigating how optical excitation of individual rare-earth ions affects quantum correlations among interacting electronic spins. Time-resolved measurements of magnetic excitation spectra following resonant optical excitation could provide microscopic insight into the mechanisms governing the relaxation and \mbox{decoherence} of coupled spins. Combining neutron scattering with simultaneous time-resolved optical spectroscopy, as planned in the further development of our platform, would allow the evolution of optically excited electronic \mbox{populations} to be correlated with changes in collective magnetic excitations.

More broadly, the experimental approach described here opens opportunities for investigating nonequilibrium phenomena in a wide variety of materials. These include the formation and relaxation of metastable states in quantum functional materials, the dynamics of structural and magnetic phase transitions, glassy dynamics~\cite{zhou2014}, and photoinduced structural transformations and ionic redistribution in photovoltaic materials~\cite{hoke2015}. Light-induced structural rearrangements in polymers and other soft matter~\cite{iwase2023} and conformational changes in biological materials~\cite{kim2012} also frequently occur on timescales accessible to time-resolved neutron scattering. The sensitivity of neutrons to both atomic and magnetic correlations and their penetrating power make laser-pump neutron-probe measurements particularly attractive for microscopic \mbox{studies} of these processes under \textit{operando} conditions.

\begin{acknowledgments}
Work at Brookhaven National Laboratory was supported by the U.S. Department of Energy (DOE), Office of Science, Office of Basic Energy Sciences, Materials Sciences and Engineering Division, under Contract No.~\mbox{DE-SC0012704}. This research used resources at the High Flux Isotope Reactor and the Spallation Neutron Source, both DOE Office of Science User Facilities operated by Oak Ridge National Laboratory. Beam time on HYSPEC was allocated under proposals \mbox{IPTS-33169} and \mbox{IPTS-34592} and on WAND$^2$ under proposal \mbox{IPTS-31700}.
\end{acknowledgments}

\makeatletter
\let\auto@bib@innerbib\@empty
\makeatother

\end{document}